\documentclass[10pt,twocolumn]{article}
\usepackage[T1]{fontenc}
\usepackage[utf8]{inputenc}
\usepackage[english]{babel}
\usepackage{lmodern}
\usepackage{microtype}
\usepackage[letterpaper,textwidth=17.8cm,textheight=24cm,columnsep=0.6cm]{geometry}
\usepackage{amsmath,amssymb}
\usepackage{graphicx,booktabs,array}
\usepackage{authblk}
\usepackage[font=small,labelfont=bf,labelsep=period]{caption}
\usepackage[numbers,sort&compress]{natbib}
\usepackage{xurl}
\usepackage[colorlinks=true,allcolors=blue]{hyperref}
\hypersetup{pdftitle={Is Retinal Cryptochrome 4a Absorption Sufficient for Moonless-Night Magnetoreception in Migratory Songbirds?},pdfauthor={Owaiss Talbi, Rishabh, Hadi Zadeh-Haghighi, Christoph Simon}}

\title{\bfseries Is Retinal Cryptochrome 4a Absorption Sufficient for Moonless-Night Magnetoreception in Migratory Songbirds?}
\author[1,2,3,*]{Owaiss Talbi}
\author[1,2,3]{Rishabh}
\author[1,2,3]{Hadi Zadeh-Haghighi}
\author[1,2,3,*]{Christoph Simon}
\affil[1]{Department of Physics and Astronomy, University of Calgary, Calgary, AB T2N 1N4, Canada}
\affil[2]{Institute for Quantum Science and Technology, University of Calgary, Calgary, AB T2N 1N4, Canada}
\affil[3]{Hotchkiss Brain Institute, University of Calgary, Calgary, AB T2N 1N4, Canada}
\affil[*]{Correspondence: \href{mailto:owaiss.talbi@ucalgary.ca}{owaiss.talbi@ucalgary.ca}, \href{mailto:csimo@ucalgary.ca}{csimo@ucalgary.ca}}
\date{December 24, 2026}

\begin{document}

\twocolumn[
\begin{@twocolumnfalse}
\maketitle
\begin{abstract}
\noindent
Night-migratory songbirds can detect Earth's magnetic field within minutes of takeoff, even on moonless nights. The leading explanation is a light-driven radical-pair reaction in the retinal protein cryptochrome 4a (CRY4a). Earlier theory bounded the precision of such a compass by assuming that the receptor absorbs every photon reaching the retina, but only photons absorbed by CRY4a can form a radical pair. Here we ask whether CRY4a absorbs enough light for the field to be detected within minutes. Scaling the absorbance of purified CRY4a measured \textit{in vitro} to the cryptochrome density calculated from measurements in a magnetosensitive bird, we find that about one in sixty thousand of the short-wavelength photons reaching the retina under a moonless sky forms a radical pair. Spin-dynamics simulations constrained by measurements on the purified protein show that the signalling yield of these pairs changes with field direction by less than a quarter of a percent. Even if all signalling events in the eye are combined, with no noise beyond Poisson fluctuations, detecting the field within minutes would need several times more CRY4a than measured so far, and precisely resolving its direction would need more still. A compass based on the canonical flavin--tryptophan radical pair is therefore hard to reconcile with how quickly songbirds orient on moonless nights, unless the pair is more sensitive to field direction \textit{in vivo} than \textit{in vitro} data suggest.

\end{abstract}
\vspace{1.5em}
\end{@twocolumnfalse}
]

\section*{Introduction}

Night-migratory songbirds can obtain directional information from Earth's magnetic field \cite{Wiltschko2023,Johnsen2005,Mouritsen2022}. Their magnetic compass is light-dependent and requires the eyes and a visual brain region, which points to a photochemical mechanism in the retina \cite{Ritz2000,Zapka2009,STAPPUT2010}. In dim monochromatic light, migratory birds orient in their seasonal direction under ultraviolet to green light but not under yellow or red light \cite{Wiltschko1993,Muheim2002,Wiltschko2007}, so the compass relies on short-wavelength photons. The most direct evidence from free-flying birds comes from Cochran \textit{et al.}, who exposed \textit{Catharus} thrushes to an eastward-rotated magnetic field during twilight and then released them into Earth's magnetic field. Instead of flying north, their seasonal migratory direction, the birds flew west that night, consistent with a magnetic compass calibrated against twilight cues in the rotated field and then used in Earth's field in flight. The deflection was already present in headings recorded within a few minutes of takeoff, on starlit nights \cite{Cochran2004}. Although no magnetoreceptor has been confirmed \textit{in vivo}, these observations constrain any proposed mechanism: it must operate under dim, short-wavelength nocturnal light, respond to Earth-strength magnetic fields, and produce a signal the nervous system can use within minutes.

The leading explanation for this light-dependent compass is the radical-pair mechanism in cryptochrome \cite{Ritz2000,Hore2016,Hiscock2016,Hiscock2019,Zadeh-Haghighi2022}, and among the avian cryptochromes the leading candidate is cryptochrome 4a (CRY4a) \cite{Xu2021,Hochstoeger2020,Zoltowski2019}. In cryptochromes such as CRY4a, blue light absorbed by the flavin cofactor drives electron transfer along a chain of tryptophan residues, creating a pair of radicals whose electron spins are correlated \cite{Maeda2012,Xu2021}. Hyperfine interactions with nearby nuclear spins drive interconversion between singlet and triplet states, and the Zeeman interaction makes this interconversion depend on the external field \cite{Timmel1998,Maeda2008,Hore2020}. Because the hyperfine interactions are anisotropic, the spin dynamics depend on the orientation of the pair relative to the field, which requires the receptor molecules to be at least partly ordered in the retina \cite{Hore2016}; since singlet and triplet states react differently, the yield of a signalling state encodes the field direction \cite{Hore2012,Rodgers2009,CINTOLESI2003}. In the European robin, CRY4 is found in the outer segments of double cones and long-wavelength-sensitive (LWS) single cones, and its retinal mRNA expression rises during the migratory season \cite{GUNTHER2018211}. Of its two splice variants \cite{Einwich2020}, CRY4b does not bind the flavin cofactor \textit{in vitro} and has not been detected as a protein in the robin retina, so the CRY4 found there is probably CRY4a \cite{Xu2025}.

Purified CRY4a shows magnetic-field effects \textit{in vitro} \cite{Xu2021}. In the eye, this effect must be detected from a limited number of radical pairs. Each pair reaches the signalling state or not by chance, so with few pairs the signal is noisy. How the retina processes this signal is not known. Earlier analyses therefore asked how well an ideal readout could do, and used information theory to find the best heading precision that this noise allows \cite{Hiscock2019,Ren2021}.

These analyses counted every photon reaching the photoreceptors as a radical pair, assuming that cryptochrome absorbs all of them \cite{Hiscock2019,Ren2021}. In the retina, however, only photons absorbed by CRY4a can form a radical pair. The fraction that CRY4a absorbs depends on how strongly each molecule absorbs and on how much CRY4a the retina contains. That amount has not been measured in any songbird. The only avian value is about $180$~ng of CRY4 per retina in young domestic chickens (\textit{Gallus gallus domesticus}) \cite{Watari2012}, which also orient with a magnetic compass \cite{Freire2005,Wiltschko2007chicken,Denzau2013}.

Here we ask whether retinal CRY4a forms enough radical pairs under a moonless sky for the field to be detected within a few minutes. We define detection as telling apart the two field directions with the most different yields. We estimate the rate at which these radical pairs form by scaling the measured \textit{in vitro} absorbance of robin CRY4a \cite{Xu2021} to the retina at the CRY4 density calculated for the only measured avian retina, and accounting for the fraction of excitations that reach the magnetically sensitive pair \cite{Timmer2023}. We obtain the change in signalling yield with field direction from spin-dynamics simulations constrained by measurements on the purified protein \cite{Xu2021}. Most of our assumptions favour the compass (\textit{Discussion}), so the CRY4a density we calculate for detection is close to the least the retina would need. We find that even if all signalling events in the eye are combined, with no noise beyond Poisson fluctuations, detection within minutes under a moonless sky requires several times the CRY4 density calculated for chickens, and resolving the field direction requires even more.

\section*{Results}

\subsection*{Counting signalling events}

Every radical pair that forms either returns to the ground state or reaches the signalling state, and only the second carries information to the nervous system. We treat each arrival in the signalling state as one event. Night-sky photons arrive as a Poisson process, and because each absorbed photon forms a pair with a fixed probability, and each pair reaches the signalling state with a fixed probability, independently of the others, the events are also a Poisson process.

The bird compares two field directions by counting events in each. We let it spend half of the total time $t$ on each direction. In one direction the whole eye then counts on average
\begin{equation}
n = R_{\rm RP}\,\langle\Phi_{\rm sig}\rangle\,\frac{t}{2}
\label{eq:count}
\end{equation}
events. Here $R_{\rm RP}$ is the rate at which radical pairs form in the whole eye, and $\langle\Phi_{\rm sig}\rangle$ is the signalling yield averaged over orientations of the radical pair relative to the field. At any fixed field direction the count is Poisson distributed. The yield changes only slightly with direction, so we use its average for all directions.

The signalling yield $\Phi_{\rm sig}(\theta,\varphi)$ depends on the direction of the field relative to the radical pair, given by the angles $\theta$ and $\varphi$ (\textit{Materials and Methods}). Two field directions give two yields, $\Phi_{\rm sig}^{(1)}$ and $\Phi_{\rm sig}^{(2)}$, and the signal is their difference. Divided by the orientation-averaged yield, it gives the relative change in yield,
\begin{equation}
\delta = \frac{\big|\Phi_{\rm sig}^{(1)} - \Phi_{\rm sig}^{(2)}\big|}{\langle\Phi_{\rm sig}\rangle}.
\label{eq:delta}
\end{equation}
The two counts therefore differ on average by $\Delta n=\delta\,n$. Both are Poisson distributed and independent, so their variances add, and the noise on their difference is $\sqrt{2n}$. For the two directions to be distinguishable, the difference must be at least as large as this noise, $\delta\,n\ge\sqrt{2n}$. The shortest total time over which they can be told apart is therefore
\begin{equation}
t = \frac{4}{R_{\rm RP}\,\langle\Phi_{\rm sig}\rangle\,\delta^{2}}.
\label{eq:tint}
\end{equation}

\subsection*{Photon absorption by retinal CRY4a}

The radical-pair formation rate $R_{\rm RP}$ depends on how many photons reach the retina, how many of those CRY4a absorbs, and how many of the absorptions form the radical pair. The first two depend on wavelength, so we compute them wavelength by wavelength. No single species has been characterized for every quantity this needs, so we combine the closest available measurements (Table~\ref{tab:inputs}).

\begin{table}[tbhp]
\centering
\caption{Inputs to the photon budget and their source species}
\label{tab:inputs}
\begin{tabular}{>{\raggedright\arraybackslash}p{2.0cm}>{\raggedright\arraybackslash}p{2.4cm}>{\raggedright\arraybackslash}p{2.8cm}}
\toprule
Quantity & Value & Species \\
\midrule
Pupil diameter & $4$~mm & Hermit thrush (\textit{Catharus guttatus}) \cite{McNeil2005} \\
Ocular media transmittance & about $0.85$ on average over $350$--$500$~nm & Song thrush (\textit{Turdus philomelos}) \cite{Olsson2021} \\
CRY4a absorption spectrum & purified, fully oxidized & European robin (\textit{Erithacus rubecula}) \cite{Xu2021} \\
CRY4 abundance & ${\sim}180$~ng per retina & Domestic chicken (\textit{Gallus gallus domesticus}), $<$P10 \cite{Watari2012} \\
Retinal area & $197.5$~mm$^2$ & Domestic chicken, P4 \cite{chick_retina_area} \\
\bottomrule
\end{tabular}
\end{table}

\subsubsection*{Photons reaching the retina}

The night sky is described by its spectral radiance $L(\lambda)$, the photon rate per unit area normal to the direction of arrival, per unit solid angle, per unit wavelength. We take it from the ESO SkyCalc implementation of the Cerro Paranal sky model \cite{Noll2012,Jones2013} for a clear moonless night. The brightness of a moonless sky varies between sites and nights. We choose settings that make it bright, which favours the compass (\textit{Materials and Methods}). The resulting illuminance, about $0.0018$~lux, is close to the top of the range measured at the thrushes' release site on starlit nights, $0.0003$--$0.002$~lux \cite{Cochran2004}. For a flat pupil facing a hemisphere of uniform sky, the effective solid angle is $\Omega_{\rm eff}=\pi$~sr (\textit{Materials and Methods}). This is the value for an eye whose field of view is filled entirely by sky, the most favourable case; a songbird's eyes face sideways, so part of each eye's field views the much darker ground. We consider a single eye, because birds still orient with one eye alone \cite{Wiltschko2002,Hein2011,Engels2012}, although to our knowledge this has not been tested within minutes or under a moonless sky. The spectral photon rate reaching the retina of one eye is
\begin{equation}
F_{\rm eye}(\lambda)=L(\lambda)\,\Omega_{\rm eff}\,S_{\rm pupil}\,T_{\rm om}(\lambda),
\label{eq:Feye}
\end{equation}
where $S_{\rm pupil}$ is the area of the $4$~mm pupil \cite{McNeil2005} and $T_{\rm om}(\lambda)$ is the ocular media transmittance of the song thrush \cite{Olsson2021}. Integrated over $350$--$500$~nm, about $5.1\times10^{7}$~photons~s$^{-1}$ reach the retina. We assume that all of them reach the CRY4a, although in some cones a coloured oil droplet filters the light first (\textit{Discussion}).

\subsubsection*{Scaling \textit{in vitro} absorbance to the retina}

We take the absorption spectrum of purified robin CRY4a (ErCRY4a) measured by Xu \textit{et al.} before illumination, when the flavin is fully oxidized, at $c_{\rm vitro}=30\,\mu$M in a cuvette with a $d_{\rm vitro}=10$~mm light path \cite{Xu2021} (Fig.~\ref{fig:absorption}\textit{C}). By the Beer--Lambert law, the absorbance of a sample depends on how many absorbing molecules the light passes per unit area of its path, which is the concentration multiplied by the path length. Dividing the measured absorbance by that number gives the decadic absorption cross section,
\begin{equation}
K(\lambda)=\frac{A_{\rm vitro}(\lambda)}{N_A\,c_{\rm vitro}\,d_{\rm vitro}},
\label{eq:Klambda}
\end{equation}
where $N_A$ is Avogadro's constant. In the retina neither the CRY4a concentration nor the thickness of the layer that holds it has been measured. However, what matters is their product, which is fixed by how many molecules lie over each unit area of retina: $N_{\rm ret}$ molecules spread over a retinal area $S_{\rm ret}$ give $N_{\rm ret}/S_{\rm ret}$ per unit area. The retinal absorbance and the fraction of photons absorbed are therefore
\begin{equation}
A_{\rm vivo}(\lambda)=K(\lambda)\,\frac{N_{\rm ret}}{S_{\rm ret}},
\quad
f_{\rm abs}(\lambda)=1-10^{-A_{\rm vivo}(\lambda)}.
\label{eq:Avivo}
\end{equation}

\subsubsection*{CRY4a abundance}

The column density $N_{\rm ret}/S_{\rm ret}$ requires the amount of CRY4a in the retina, which has not been measured in any songbird. Watari \textit{et al.} estimated about $180$~ng of CRY4 per retina in young chickens \cite{Watari2012}, spread over a retinal area of $197.5$~mm$^2$ \cite{chick_retina_area}. With the molecular weight of $61$~kDa \cite{Watari2012}, the number of CRY4 molecules per retina and their areal density are
\begin{equation}
\begin{gathered}
N_{\rm ret}=\frac{180\times10^{-9}~\mathrm{g}}{61\times10^{3}~\mathrm{g\,mol^{-1}}}\,N_A\approx1.78\times10^{12},\\
\frac{N_{\rm ret}}{S_{\rm ret}}\approx9.0\times10^{15}~\mathrm{m^{-2}},
\end{gathered}
\label{eq:Nret}
\end{equation}
an areal density of $0.91$~ng~mm$^{-2}$, calculated from measurements in young chickens, which we use as the reference density. At this density the retinal absorbance peaks at $1.7\times10^{-5}$ (Fig.~\ref{fig:absorption}\textit{D}).

The reference density is not an estimate for a migratory bird. It rests on a whole-retina measurement in which the strongest CRY4 signal came from the ganglion cell layer and photoreceptor labelling was weak and confined to inner segments, probably of rods \cite{Watari2012}, whereas the candidate magnetoreceptor is the CRY4a in the cone outer segments \cite{GUNTHER2018211}. The measurement also does not distinguish CRY4a from CRY4b, which may be expressed at a low level in the chicken retina \cite{Einwich2020}. Only part of the $180$~ng is therefore likely to be CRY4a in cone outer segments, so treating all of it as such favours the compass. How retinal CRY4 levels change with age is not known. Chickens do have a magnetic compass \cite{Freire2005,Wiltschko2007chicken}, which in chicks works from about 8 days after hatching \cite{Denzau2013}, but they are not migrants and, unlike the European robin, do not raise retinal \textit{CRY4} expression in the migratory season \cite{GUNTHER2018211}, so a migratory bird could carry more CRY4a. We therefore use it as a reference, and ask whether it is enough to detect the field within behavioural time and, if not, what density would be.

 \subsubsection*{From absorbed photons to radical pairs}

\begin{figure*}[t]
\centering
\includegraphics[width=1\textwidth]{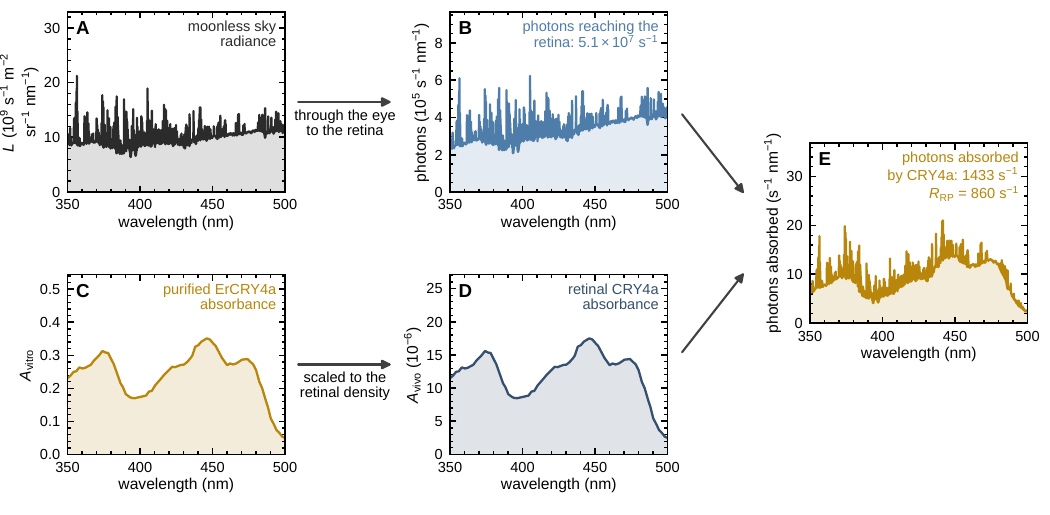}
\caption{Rate at which retinal CRY4a forms radical pairs under a moonless sky, from the night-sky photons that reach one eye. (\textit{A}) Spectral radiance $L(\lambda)$ of a bright moonless sky from the ESO SkyCalc model \cite{Noll2012,Jones2013}. (\textit{B}) Photons reaching the retina, $F_{\rm eye}(\lambda)$, after entering one eye through the pupil and ocular media (Eq.~\ref{eq:Feye}); inputs and their sources are in Table~\ref{tab:inputs}. About $5.1\times10^{7}$~s$^{-1}$ reach the retina over $350$--$500$~nm. (\textit{C}) Absorbance $A_{\rm vitro}$ of purified, fully oxidized ErCRY4a at $30\,\mu$M in a $10$~mm cuvette \cite{Xu2021}. (\textit{D}) The absorbance of \textit{C} scaled to the retina at the reference density, $0.91$~ng~mm$^{-2}$, giving the retinal absorbance $A_{\rm vivo}$ (Eqs.~\ref{eq:Klambda}--\ref{eq:Nret}). (\textit{E}) Photons absorbed by CRY4a, $F_{\rm eye}(\lambda)\,f_{\rm abs}(\lambda)$, combining \textit{B} and \textit{D}, where $f_{\rm abs}=1-10^{-A_{\rm vivo}}$ is the fraction absorbed. Its integral, about $1430$~s$^{-1}$, is the rate at which CRY4a absorbs photons; with $60\%$ of absorptions reaching the composite radical pair \cite{Timmer2023}, that pair forms at $R_{\rm RP}\approx860$~s$^{-1}$.}
\label{fig:absorption}
\end{figure*}

At the reference density CRY4a absorbs about $1430$ of the photons that reach the retina each second (Fig.~\ref{fig:absorption}\textit{E}). The visual pigments in the same outer segments also absorb in this band. They may absorb part of the light before it reaches CRY4a. We neglect this, so we may overestimate the absorption.

Not every photon absorbed by CRY4a forms the magnetically sensitive radical pair. After excitation, an electron hole moves along a chain of four tryptophans, Trp$_{\rm A}$ to Trp$_{\rm D}$, and the long-lived composite pair modelled here forms only once it reaches Trp$_{\rm C}$, which equilibrates with Trp$_{\rm D}$ \cite{Xu2021} (\textit{Materials and Methods}). Transient absorption on wild-type ErCRY4a gives a yield of $100\%$ for the first transfer step, to Trp$_{\rm A}$, and of $78\%$ and $77\%$ for the second and third, which move the hole to Trp$_{\rm B}$ and then to Trp$_{\rm C}$ \cite{Timmer2023}, so a fraction $\phi_{\rm RP}=0.60$ of absorbed photons produces the magnetically sensitive pair. The whole-eye rate at which it forms is
\begin{equation}
R_{\rm RP}=\phi_{\rm RP}\int F_{\rm eye}(\lambda)\,f_{\rm abs}(\lambda)\,d\lambda\approx860~\mathrm{s^{-1}}.
\label{eq:RRP}
\end{equation}

\subsection*{Directional response of the CRY4a radical pair}

The mean yield $\langle\Phi_{\rm sig}\rangle$ and the relative change in yield $\delta$ depend on the spin dynamics and reactions of the radical pair, which we model. The model has four unknown rates; we keep every set of rates that fits the \textit{in vitro} measurements on robin CRY4a within their $95\%$ confidence region, the accepted rate sets (\textit{Materials and Methods}), and ask how strongly their yield can respond to field direction.

\begin{figure*}[htbp]
\centering
\includegraphics[width=0.5\textwidth]{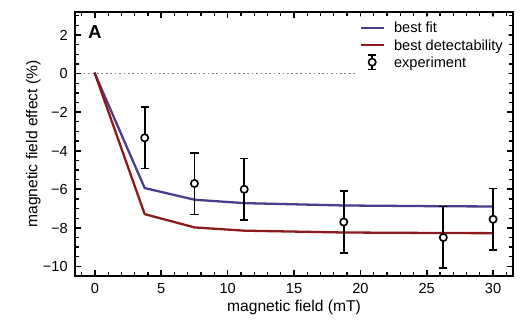}\hfill
\includegraphics[width=0.5\textwidth]{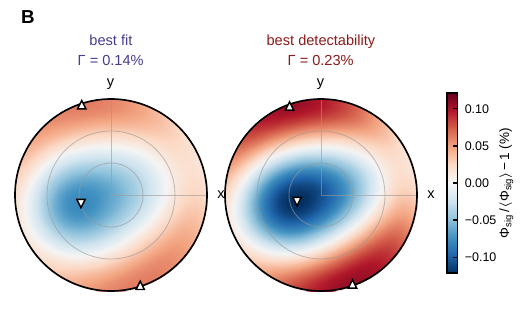}
\caption{Directional response of the CRY4a radical pair at geomagnetic field strength, for rate constants consistent with the measured magnetic-field effect. (\textit{A}) Magnetic-field effect on the radical yield of wild-type ErCRY4a at pH~8 measured by Xu \textit{et al.}~\cite{Xu2021} (points), and the effect predicted by each rate set for the freely tumbling protein, with isotropic couplings and no dipolar term, computed at the measured fields and joined by lines. Purple, the rate set that best fits the data; red, the best-detectability set, the rate set whose directional signal is easiest to detect among those consistent with the data. (\textit{B}) Predicted change in the signalling yield, relative to its orientation average $\langle\Phi_{\rm sig}\rangle$, over all directions of a $54.7\,\mu$T field, for the two rate sets of \textit{A} on a common colour scale, with the full anisotropic hyperfine and dipolar tensors. The centre of each map is the field along the normal to the flavin ring and the rim is the field in the ring plane; grey rings mark $30^\circ$ and $60^\circ$ from the normal, and $x$ and $y$ are in-plane axes (\textit{Materials and Methods}). Because the yield is the same for opposite field directions, each hemisphere contains every direction, and opposite points on the rim are the same field axis. Triangles mark the maximum ($\blacktriangle$) and minimum ($\blacktriangledown$) yield, and $\Gamma$ is their difference divided by $\langle\Phi_{\rm sig}\rangle$. Both panels use the N5, N10 and NE1 nuclei with the tensors of Table~\ref{tab:tensors}. Rate constants are given in \textit{Materials and Methods}.}
\label{fig:spin}
\end{figure*}

In the retina CRY4a is thought to be immobilised and oriented \cite{Hore2016}, so for every accepted rate set we compute the signalling yield over all field directions in a $54.7\,\mu$T field, the strength of Earth's field where the tracked thrushes were released, with the full anisotropic tensors and the dipolar coupling (\textit{Materials and Methods}). How strongly the radical pair responds to field direction is set by the full range of its yield over all field directions. We call this range, relative to the mean yield, the directional response,
\begin{equation}
\Gamma = \frac{\Phi_{\rm sig}^{\max} - \Phi_{\rm sig}^{\min}}{\langle\Phi_{\rm sig}\rangle}.
\label{eq:contrast}
\end{equation}
It is the largest $\delta$, between the directions of maximum and minimum yield. All accepted rate sets are consistent with the \textit{in vitro} data (two are shown in Fig.~\ref{fig:spin}\textit{A}), but they are not equally good compasses. Across them, $\langle\Phi_{\rm sig}\rangle$ ranges from $0.48$ to $0.90$ and $\Gamma$ from $0.083\%$ to $0.23\%$. The time to tell apart the directions of maximum and minimum yield at the reference density, Eq.~\ref{eq:tint} with $\delta=\Gamma$, therefore ranges from $28$ to $130$~minutes. We use the accepted set with the shortest time, which we call the best-detectability set, so that the rates are chosen in the compass's favour. The same set is also the most favourable for telling apart directions closer together (\textit{Materials and Methods}).

The best-detectability set has $\langle\Phi_{\rm sig}\rangle=0.549$ and $\Gamma=0.23\%$, the largest directional response of the accepted sets; its yield is highest with the field in the plane of the flavin ring and lowest with the field about $23^\circ$ from the ring normal. The best-fitting set has a similar pattern, with its minimum about $29^\circ$ from the ring normal, but a weaker directional response, $\Gamma=0.14\%$ (Fig.~\ref{fig:spin}\textit{B}), which would make this time about $1.8$ times longer.

\subsection*{Detection and angular resolution}

For detection, as defined above, $\delta=\Gamma$. With $R_{\rm RP}\approx860$~s$^{-1}$, $\langle\Phi_{\rm sig}\rangle=0.549$ and $\Gamma=0.23\%$, Eq.~\ref{eq:tint} shows that an eye carrying CRY4a at the reference density would have to count signalling events for about $28$~minutes to detect the field at a signal-to-noise ratio of one (Fig.~\ref{fig:requirement}\textit{A}).

Detection is the easiest task a compass faces. A compass must also resolve the field direction. How precisely a bird needs to do this with its magnetic compass is not known \cite{Lefeldt2015}. Migratory songbirds still orient when the field is tilted a few degrees from vertical or horizontal \cite{Akesson2001,Lefeldt2015,Schwarze2016}. The tests in steep fields suggest that songbirds detect the field axis to better than $5^\circ$ \cite{Hiscock2016}, but these tests last much longer than a few minutes. We therefore use $15^\circ$ and $5^\circ$ as illustrations.

For two field directions an angle $\Delta$ apart, we take $\delta(\Delta)$, the largest relative change in yield between any two such directions (\textit{Materials and Methods}). For $\Delta=15^\circ$ it is $0.060\%$, and at the reference density the two directions can be told apart after about $6.7$~hours. For $\Delta=5^\circ$ it is $0.020\%$, and this takes about $59$~hours (Fig.~\ref{fig:requirement}\textit{A}).

\textit{Catharus} thrushes used Earth's magnetic field within a few minutes of takeoff on starlit nights \cite{Cochran2004}, so at the reference density a CRY4a compass would be several times too slow even for detection. Because the retinal absorbance is far below one, $R_{\rm RP}$ is proportional to the CRY4a density, and Eq.~\ref{eq:tint} gives the density needed within a target time $t$, relative to the reference density,
\begin{equation}
\frac{N_{\rm ret}^{\rm req}}{N_{\rm ret}^{\rm ref}}
=
\frac{R_{\rm RP}^{\rm req}}{R_{\rm RP}^{\rm ref}},
\quad
R_{\rm RP}^{\rm req}=\frac{4}{\langle\Phi_{\rm sig}\rangle\,t\,\delta^{2}}.
\label{eq:density_req}
\end{equation}
Cochran \textit{et al.} give no exact time, so we take 5 minutes, for both counts together, as an illustration. The treated birds took off directly from within the coil system that rotated the field \cite{Cochran2004}, so they could use Earth's field only after takeoff. Within 5 minutes, detection requires $5.5$ times the reference density, and telling apart directions $15^\circ$ or $5^\circ$ apart requires $80$ and $703$ times (Fig.~\ref{fig:requirement}\textit{B}). These are best cases for angular resolution, taking the two directions wherever on the sphere the yield changes fastest. In a real bird, the inclination of the field limits which directions CRY4a can compare, so the requirement is higher (\textit{Discussion}).

\subsection*{Additional noise beyond Poisson statistics}

\begin{figure*}[tbhp]
\centering
\includegraphics[width=0.5\textwidth]{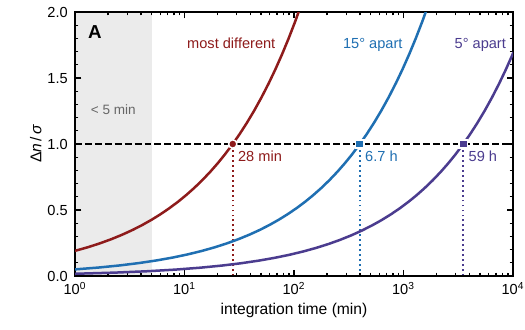}\hfill
\includegraphics[width=0.5\textwidth]{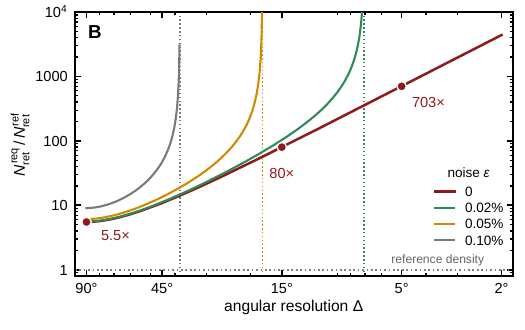}
\caption{Detection time and required CRY4a density for the best-detectability rate set. (\textit{A}) Signal-to-noise ratio $\Delta n/\sigma$ against the total integration time $t$ for an eye at the reference density, $R_{\rm RP}=860$~s$^{-1}$, without multiplicative noise. The bird counts for $t/2$ in each of two field directions; $\Delta n$ is the difference between the two counts and $\sigma=\sqrt{2n}$ its Poisson noise, with $n$ the mean of one count. The directions are the most different ones, of maximum and minimum yield (red), which use the directional response $\Gamma=0.23\%$, or two directions $15^\circ$ (blue) or $5^\circ$ (purple) apart, which use $\delta(\Delta)=0.060\%$ and $0.020\%$. The ratio grows as $\sqrt{t}$ and reaches one (dashed) after about $28$~min, $6.7$~h and $59$~h. The shaded region marks the first 5~min, the time used in \textit{B}. (\textit{B}) CRY4a density, relative to the reference density (dotted), needed to tell apart two field directions within 5~min, against the angular resolution $\Delta$ between them, without multiplicative noise (red) and for $\varepsilon=0.02$, $0.05$ and $0.10\%$, Eq.~\ref{eq:density_req} with $\delta=\delta(\Delta)$ and $\delta^{2}-2\varepsilon^{2}$ in place of $\delta^{2}$; $\Delta=90^\circ$ gives the most different directions. Each noisy curve diverges where $\delta(\Delta)$ falls to $\sqrt{2}\,\varepsilon$ (vertical dotted lines), the finest resolution possible at that noise. Five minutes is an illustrative choice; the requirement scales inversely with this time.}
\label{fig:requirement}
\end{figure*}

Poisson noise is not the only noise a counter faces. Anything that randomly raises or lowers the number of events from one count to the next adds further noise. These changes have nothing to do with the field direction, yet to the bird they look the same as a change in it. Changes that affect both counts equally largely cancel in the comparison, so what matters is how the counts change relative to each other. We represent these relative changes as multiplicative noise: the expected value of each count varies at random and independently, with a standard deviation equal to a fraction $\varepsilon$ of its mean. By the law of total variance, each count then has variance $n+\varepsilon^{2}n^{2}$, and the variance of their difference is
\begin{equation}
\sigma^{2} = 2n + 2\,\varepsilon^{2} n^{2}.
\label{eq:var_eps}
\end{equation}
Poisson noise grows as $\sqrt{n}$, more slowly than the signal $\delta n$; multiplicative noise grows in proportion to $n$, at the same rate as the signal, so integrating for longer does not remove it. Requiring $\delta n \ge \sigma$ gives
\begin{equation}
t = \frac{4}{R_{\rm RP}\,\langle\Phi_{\rm sig}\rangle\,\big(\delta^{2} - 2\varepsilon^{2}\big)},
\label{eq:tint_eps}
\end{equation}
which reduces to Eq.~\ref{eq:tint} for $\varepsilon = 0$ and diverges as $\varepsilon \to \delta/\sqrt{2}$. Once the multiplicative noise reaches $\delta/\sqrt{2}$, the two directions cannot be told apart however long the eye integrates. This limit does not depend on $R_{\rm RP}$, so neither more light nor more CRY4a removes it. The required density follows from Eq.~\ref{eq:density_req} with $\delta^{2}-2\varepsilon^{2}$ in place of $\delta^{2}$ (Fig.~\ref{fig:requirement}\textit{B}).

For detection, multiplicative noise matters increasingly as it approaches $\Gamma/\sqrt{2}\approx0.16\%$. The requirement is $6.1$ times the reference density for $\varepsilon=0.05\%$ and $9.1$ times for $\varepsilon=0.10\%$, and beyond $\varepsilon=0.16\%$ no density is enough. For angular resolution, it sets a floor that no density can pass. Two directions $\Delta$ apart can be told apart only if $\delta(\Delta)$ exceeds $\sqrt{2}\,\varepsilon$, so the finest resolution possible is about $38^\circ$ for $\varepsilon=0.10\%$, $18^\circ$ for $0.05\%$ and $7^\circ$ for $0.02\%$. To resolve $15^\circ$, the multiplicative noise must therefore stay below about $0.04\%$.

\section*{Discussion}

We asked whether retinal CRY4a forms enough radical pairs under a moonless sky for a bird to detect the field within the few minutes it takes to set its heading. At the reference density, which rests on the only avian CRY4 measurement, about one in sixty thousand of the photons reaching the retina forms a radical pair. The pairs that do form also respond weakly to field direction. Simulations constrained by \textit{in vitro} measurements show that their signalling yield changes by less than a quarter of a percent, even for the reaction rates most favourable to detection. Together, these mean that detecting the field within 5 minutes needs between five and six times the reference density. Resolving field directions $15^\circ$ apart, an illustrative precision, needs about eighty times.

The required density is inversely proportional to the light, so these requirements are specific to moonless nights. Our sky is near the bright end of the range measured on the starlit nights of the thrush experiment \cite{Cochran2004}. For a darker moonless sky of about $0.0009$~lux from the same model (\textit{Materials and Methods}), the required density would be about $1.9$ times higher, or eleven times the reference density for detection within 5 minutes. The darkest nights measured at the release site, at $0.0003$~lux, would require more still.

These numbers are close to lower bounds, because nearly every assumption we have made favours the compass. We let the bird compare any two field directions. A real bird compares directions by turning its body or head, as in the head scans of caged migrants, which turn the head more than $60^\circ$ to either side \cite{MOURITSEN20041946}. The field keeps its inclination as it turns, so CRY4a sees a limited part of the sphere. This raises the requirement further, to about twelve times the reference density for detection within 5 minutes, and to hundreds or thousands of times for resolving headings $15^\circ$ or $5^\circ$ apart (\textit{Materials and Methods}).

We also ignore the coloured oil droplets that filter light before it reaches CRY4a in some cones. In the robin, CRY4a is found in double cones and LWS single cones \cite{GUNTHER2018211}, but how it is shared among them is not known. Droplets block nearly all of the light considered here in the LWS single cones, and more than half of the light CRY4a could use in the principal members of the double cones \cite{Rotov2022,HartVorobyev2005}. This filtering has been used to argue against CRY4 in these cones as the magnetoreceptor \cite{Wiltschko2019}. Whether the accessory members have a droplet is unclear \cite{Gunther2024,Rotov2022}; we assume none. With equal amounts of CRY4a in each cell, the droplets would raise the required density about $1.5$ times. With all of it in the principal members, they would raise it about $2.4$ times.

Other assumptions favour the compass too. The retina is curved, so its molecules probably point different ways. Most would then sit at less favourable orientations, so the change in the combined count would likely be smaller. We ignore the visual pigments in the cone outer segments that hold CRY4a, which may absorb part of the light before it reaches CRY4a. We assume each eye sees only sky, although part of its view is the much darker ground. For each field direction, we also add every signalling event in the eye into one count, as if the whole retina were a single sensor. Whether the retina can do this is not known. Human vision comes close when people tell apart two dim flashes, which they do almost as well as photon statistics allow \cite{Kilpelainen2024}. There, however, the photons arrive within a fraction of a second on a small patch of retina. CRY4a events are instead spread across the whole retina, and whether a bird can combine them as well over minutes is unknown. Finally, our spin model keeps only three nitrogen nuclei. In a similar flavin--tryptophan model, the directional response fell more than tenfold when the number of nuclei was raised from $14$ to $27$ \cite{Hiscock2019}, so the real directional response may be weaker still.

Making any of these assumptions more realistic would raise the required density. The main choice that works against the compass is counting a single eye. We do so because birds still orient with one eye covered \cite{Wiltschko2002,Hein2011,Engels2012}. Combining both eyes perfectly would halve the required density.

Amplifying the signal after the radical pairs have formed does not help. Gain applied downstream multiplies the signal, the Poisson noise and any multiplicative noise by the same factor, so it changes none of the ratios that decide detection. Real circuits do worse, because each synapse adds noise. In daylight, a guinea-pig retina loses six- to twelve-fold in contrast sensitivity across its first two synapses \cite{Borghuis2009}. Only changes at or before the radical-pair stage, which increase the number of events or the directional response of each, can lower the requirement. One such change would be an antenna chromophore, which in many photolyases absorbs light and passes the energy to the flavin. This raises the event rate without more protein. ErCRY4a, however, binds neither candidate antenna pigment, 8-HDF or MTHF \cite{PATTANIAMEERJAN2026118094}. Other cofactors in the native protein have not been ruled out, but this route currently has no experimental support.

A radical pair with a stronger directional response would lower the required density and let the compass tolerate more multiplicative noise. The required density falls with the square of this response. Several mechanisms could strengthen the response. A longer-lived radical pair would help. Xu \textit{et al.} estimate that a lifetime of at least about $1\,\mu$s is needed for sensitivity to a $50\,\mu$T field \cite{Xu2021}, compared with $216$~ns for our best-detectability set. If its spins stay coherent for longer than a few microseconds, such a pair can also develop a sharp feature in its angular response \cite{Hiscock2016}. In the hybrid model of Hore, a magnetite particle amplifies the field felt by nearby radical pairs, giving a sensor potentially $10$ to $100$ times more sensitive than radical pairs alone \cite{Hore2026}. Chiral-induced spin selectivity in the electron-transfer chain can also increase the sensitivity of radical pairs to the direction of a weak field \cite{Luo2021}, and so can spin-selective reactions with a scavenger radical \cite{Kattnig2017}.

A different radical pair could also be involved. The photo-generated $[\mathrm{FAD}^{\bullet-}\ \mathrm{TrpH}^{\bullet+}]$ pair may not be the only magnetically sensitive step in the cryptochrome photocycle. Robins still orient when the magnetic field is present only during the dark intervals between light pulses, which has been taken to indicate a magnetically sensitive step after light absorption, such as the light-independent re-oxidation of the flavin \cite{Wiltschko2016}. The radical pair formed in that step has not been identified. Superoxide has been proposed as the partner radical, but it is small and rotates freely, so its electron spin relaxes too quickly to respond to a $50\,\mu$T field unless it is tightly bound \cite{PlayerHore2019}. Schemes involving a third radical can relax this constraint \cite{KattnigJPCB2017,Deviers2022}. Such a pathway would still depend on light, because the flavin must first be photoreduced, so its event rate cannot exceed the photon absorption rate estimated here. Its directional response, however, could be much stronger. A partner radical with few hyperfine couplings can make the yield far more sensitive to field direction than in the flavin--tryptophan pair \cite{Lee2014}. If such a pathway exists, the canonical model is incomplete, and the requirement would have to be recomputed.

Another unresolved puzzle may point the same way. Radiofrequency fields thousands of times weaker than Earth's field disrupt the magnetic compass of migratory songbirds \cite{Engels2014,Hore2026RF}. Simple radical-pair models predict that such fields should barely change the reaction yield \cite{Hore2026RF}. Explaining the effect may need spin coherence and radical-pair lifetimes far longer than expected, a separate sensory system, or a mechanism not yet known \cite{Hore2026RF,Kavokin2026}.

Our results motivate two measurements. The first is how precisely birds resolve the field direction with the magnetic field alone, under moonless-night light levels, which would show how much CRY4a is required. The second is the CRY4a density in the cone outer segments of a migratory songbird, which would show whether it reaches that level.

In conclusion, for the photo-generated radical pair studied here, a CRY4a compass falls short at the reference density, even under assumptions that favour it. Counting only the photons that CRY4a absorbs sets a stricter limit than earlier analyses, which counted every photon reaching the retina \cite{Hiscock2019,Ren2021}. Even with signalling events combined across the entire retina and no noise beyond Poisson fluctuations, detecting the field within minutes under a moonless sky requires a CRY4 density several times higher than that calculated for young chickens. Precisely resolving the field direction requires a density tens to thousands of times higher. Unless the retina holds more CRY4a than measured so far, the compass appears to require a radical pair that responds to field direction more strongly than simulations constrained by \textit{in vitro} data suggest, or to require additional elements that have not yet been identified.

\section*{Materials and Methods}

\subsection*{Night-sky photon budget}
The sky model includes scattered starlight, zodiacal light and airglow, the faint light emitted by the upper atmosphere \cite{Noll2012,Jones2013}. We evaluate it at $45^\circ$ altitude for the first third of the night, with settings that make the moonless sky bright. We use a solar radio flux of $228$ solar flux units, because airglow brightens with solar activity, and the April--May season, when the modelled airglow continuum is brightest \cite{Noll2012}. The line of sight lies in the ecliptic plane, $135^\circ$ in longitude from the Sun, where zodiacal light is strong. For the darker sky in the \textit{Discussion} we change the solar radio flux, to $95$ solar flux units, and the line of sight, to the ecliptic pole, where zodiacal light is faint. These two fluxes are the limits of the data behind the model \cite{Noll2012}.

A flat pupil sees the hemisphere in front of it, and light arriving at an angle $\psi$ to its axis meets a projected area $S_{\rm pupil}\cos\psi$. For a uniform sky, the effective solid angle is therefore
\begin{equation}
\Omega_{\rm eff}=\int_{\rm hemisphere}\cos\psi\,d\Omega=\pi~{\rm sr}.
\label{eq:Omega_eff}
\end{equation}

Cochran \textit{et al.} report light levels in lux \cite{Cochran2004}, a unit defined by the sensitivity of the human eye. To compare our skies with their measurements, we convert each to lux,
\begin{equation*}
E_{\rm v}=683~{\rm lm\,W^{-1}}\;\Omega_{\rm eff}\int L(\lambda)\,\frac{hc}{\lambda}\,V(\lambda)\,d\lambda,
\end{equation*}
where $hc/\lambda$ is the photon energy, $V(\lambda)$ is the sensitivity of the human eye in daylight, as standardized by the International Commission on Illumination (CIE) \cite{CIE2019photopic}, and $683$~lm~W$^{-1}$ is the constant that defines the lumen. This conversion does not enter the photon budget.

\subsection*{Radical-pair model}
We model the $[\mathrm{FAD}^{\bullet-}\ \mathrm{TrpH}^{\bullet+}]$ radical pair of ErCRY4a. The flavin radical (A) is represented by its nitrogen nuclei N5 and N10 and the tryptophan radical (B) by its indole nitrogen NE1, all spin-1. The same three nitrogens have been used before as a reduced model of the flavin--tryptophan pair \cite{Xu2021,Kattnig2017}. All hyperfine and dipolar tensors are from Benjamin \textit{et al.}~\cite{Benjamin2025} (Table~\ref{tab:tensors}).

We describe the field direction in the frame of the tensors in Table~\ref{tab:tensors}, which is the principal-axis frame of the N5 hyperfine tensor: $z$, the axis of the largest coupling, is the normal to the flavin ring, and $x$ and $y$ lie in the ring plane \cite{Benjamin2025}. Here $\theta$ is the angle between the field and the ring normal, and $\varphi$ is the azimuth of the field in the ring plane, measured from $x$. For a field of magnitude $B$, the spin Hamiltonian is
\begin{equation}
\begin{split}
\hat{H}(\theta,\varphi)
={}&
\gamma_e B\left(\sin\theta\cos\varphi\,\hat{S}_x+\sin\theta\sin\varphi\,\hat{S}_y\right.\\
&\left.+\cos\theta\,\hat{S}_z\right)\\
&+ \sum_{i\in A}\hat{\mathbf{S}}_A\cdot\mathbf{A}_i\cdot\hat{\mathbf{I}}_i
+ \sum_{j\in B}\hat{\mathbf{S}}_B\cdot\mathbf{A}_j\cdot\hat{\mathbf{I}}_j\\
&+ \hat{\mathbf{S}}_A\cdot\mathbf{D}\cdot\hat{\mathbf{S}}_B,
\end{split}
\label{eq:rpm_hamiltonian}
\end{equation}
where $\hat{S}_x$, $\hat{S}_y$ and $\hat{S}_z$ are the components of the total electron spin $\hat{\mathbf{S}}_A+\hat{\mathbf{S}}_B$, $\gamma_e=1.76\times10^{11}$~rad~s$^{-1}$~T$^{-1}$ is the magnitude of the electron gyromagnetic ratio, $\mathbf{A}_i$ are the hyperfine tensors and $\mathbf{D}$ is the dipolar tensor, given in mT (Table~\ref{tab:tensors}) and converted to angular frequency with the same factor $\gamma_e$. We neglect the exchange interaction, which decays exponentially with radical separation, and keep the dipolar coupling, which falls off more slowly, as its inverse cube.

We take the field at the release site of the tracked thrushes \cite{Cochran2004}, near Champaign, Illinois ($40.1^\circ$\,N, $88.2^\circ$\,W), in May 2003 from the International Geomagnetic Reference Field \cite{Alken2021}. It has strength $B=54.7\,\mu$T and inclination $I=68.85^\circ$.

The spin state of the pair is described by its density operator $\hat{\rho}$, which evolves under the Liouville master equation,
\begin{equation}
\begin{gathered}
\frac{d\hat{\rho}(t)}{dt}=-\hat{\hat{\mathcal{L}}}(\theta,\varphi)\,\hat{\rho}(t),\\
\hat{\hat{\mathcal{L}}}(\theta,\varphi)=i\hat{\hat{\mathcal{H}}}(\theta,\varphi)+\hat{\hat{\mathcal{K}}}+\hat{\hat{\mathcal{R}}},\\
\hat{\hat{\mathcal{R}}}=\sum_{X=A,B} r_X\Big[\tfrac{3}{4}\,\hat{1}\otimes\hat{1}-\!\!\sum_{\alpha=x,y,z}\!\!\hat{S}_{X\alpha}\otimes\hat{S}_{X\alpha}^{T}\Big],
\end{gathered}
\label{eq:rpm_liouville}
\end{equation}
where $\hat{\hat{\mathcal{H}}}$ is the Hamiltonian superoperator, $\hat{\hat{\mathcal{K}}}$ is the chemical reaction superoperator and $\hat{\hat{\mathcal{R}}}$ is the spin relaxation superoperator. Motion within the protein relaxes the electron spins of the pair \cite{Worster2016,Gruning2024}; we represent this relaxation with a random-local-field model with rates $r_A$ and $r_B$ for the two radicals~\cite{Kattnig2016B}, where $\hat{S}_{X\alpha}$ is the $\alpha$ component of the electron spin of radical $X$. Photoinduced electron transfer forms the pair in a singlet state, and at body temperature the nuclear spins are effectively unpolarised, so $\hat{\rho}(0)=\hat{P}_S/M$, with $\hat{P}_S$ the singlet projector and $M=27$ the nuclear spin multiplicity.

\begin{table}[tbp]
\centering
\caption{Hyperfine and dipolar tensors used in the spin-dynamics calculations, in mT. Time averages from the 953-ns molecular-dynamics simulation of ErCRY4a by Benjamin \textit{et al.}~\cite{Benjamin2025}.}
\label{tab:tensors}
\renewcommand{\arraystretch}{1.15}
\begin{tabular}{lc}
\toprule
Interaction & Tensor (mT) \\
\midrule
FAD$^{\bullet-}$ N5 &
$\begin{pmatrix} -0.01470 & 0 & 0\\ 0 & 0.00280 & 0\\ 0 & 0 & 1.71925\end{pmatrix}$ \\[14pt]
FAD$^{\bullet-}$ N10 &
$\begin{pmatrix} 0.00501 & 0.00019 & -0.00812\\ 0.00019 & 0.0155 & 0.00777\\ -0.00812 & 0.00777 & 0.57609\end{pmatrix}$ \\[14pt]
TrpH$^{\bullet+}$ NE1 &
$\begin{pmatrix} 0.54818 & -0.03906 & -0.45739\\ -0.03906 & 0.04261 & 0.04645\\ -0.45739 & 0.04645 & 0.45515\end{pmatrix}$ \\[14pt]
Dipolar, $\mathbf{D}$ &
$\begin{pmatrix} -0.32445 & -0.1989 & 0.42318\\ -0.1989 & 0.26868 & 0.12887\\ 0.42318 & 0.12887 & 0.05578\end{pmatrix}$ \\
\bottomrule
\end{tabular}
\end{table}

Following Xu \textit{et al.}~\cite{Xu2021}, singlet pairs recombine to the ground state at rate $\bar{k}_r$, and pairs in any spin state react forward to the signalling state at rate $\bar{k}_f$,
\begin{equation}
\hat{\hat{\mathcal{K}}}
=
\frac{\bar{k}_r}{2}
\left[
\hat{P}_S\otimes\hat{1}
+
\hat{1}\otimes\hat{P}_S^{T}
\right]
+
\bar{k}_f\,\hat{1}\otimes\hat{1}.
\label{eq:reaction_superoperator}
\end{equation}
The signalling yield is the fraction of pairs that leave through the forward route,
\begin{equation}
\Phi_{\rm sig}(\theta,\varphi)
=
\bar{k}_f\int_0^\infty \mathrm{Tr}\!\left[\hat{\rho}(t;\theta,\varphi)\right]dt.
\label{eq:rpm_signalling_yield}
\end{equation}
The rate constants are those of a composite pair. In wild-type ErCRY4a electron transfer extends past Trp$_{\rm C}$ to Trp$_{\rm D}$, so two radical pairs coexist, $\mathrm{RP_C}=[\mathrm{FAD}^{\bullet-}\ \mathrm{Trp_C H}^{\bullet+}]$ and $\mathrm{RP_D}=[\mathrm{FAD}^{\bullet-}\ \mathrm{Trp_D H}^{\bullet+}]$. They interconvert at ${\sim}10^{10}$~s$^{-1}$, more than two orders of magnitude faster than recombination or the forward reaction and more than an order of magnitude faster than singlet--triplet interconversion, so they remain in equilibrium throughout the life of the pair and can be treated as a single composite pair \cite{Xu2021}. Its rate constants are averages weighted by the equilibrium fraction $f_C$ of $\mathrm{RP_C}$,
\begin{equation}
\bar{k}_r = f_C\, k_{Cr} + (1-f_C)\,k_{Dr},
\quad
\bar{k}_f = f_C\, k_{Cf} + (1-f_C)\,k_{Df},
\label{eq:composite_rates}
\end{equation}
where $k_{Cr}$ and $k_{Dr}$ are the recombination and $k_{Cf}$ and $k_{Df}$ the forward rate constants of the two pairs. The spin dynamics depend on these averages, so four rates remain unknown: $\bar{k}_r$, $\bar{k}_f$, $r_A$ and $r_B$.

\subsection*{Constraining the rates}
We constrain these rates with two measurements on purified wild-type ErCRY4a \cite{Xu2021}, following the composite-pair treatment of Xu \textit{et al.} and assuming that the rates of the protein in solution carry over to the retina.

The first is the lifetime of the pair. Transient absorption shows that the radical pairs decay with a time constant of about $100$~ns \cite{Xu2021}. Because only singlet pairs recombine, and on average a quarter of the population is singlet, a pair decays with lifetime $\tau\simeq(\tfrac{1}{4}k_r+k_f)^{-1}$ \cite{Xu2021}. We sample the rate constants of $\mathrm{RP_C}$ and $\mathrm{RP_D}$ with a scrambled Sobol sequence over ranges extending about a decade on either side of the values discussed by Xu \textit{et al.}, with $f_C$ between $0.01$ and $0.4$ and $r_A$ and $r_B$ between $5\times10^{5}$ and $5\times10^{6}$~s$^{-1}$. We fix $k_{Dr}$ at $3.4\times10^{5}$~s$^{-1}$, the electron-transfer rate Xu \textit{et al.} computed for $\mathrm{RP_D}$ \cite{Xu2021}, and keep sets for which both pairs decay within $30$ to $300$~ns, a factor of about three either side of the measurement. Keeping one sample from each group with similar rates leaves $910$ rate sets. The lifetime fixes the sum $\tfrac{1}{4}k_r+k_f$ but not how the decay is shared between recombination and the forward reaction, nor how fast the spins relax.

The second measurement constrains that division and the relaxation rates: the magnetic-field effect on the radical yield at pH~8, measured at six field strengths between $3.75$ and $30$~mT \cite{Xu2021}. The purified protein tumbles freely, so we compute the field effect of each rate set, $\mathrm{MFE}(B)=[\Phi_{\rm sig}(B)-\Phi_{\rm sig}(0)]/\Phi_{\rm sig}(0)$, with isotropic hyperfine couplings and no dipolar term. We compare it with data from figure 2a of ref.~\cite{Xu2021}, through $\chi^{2}=\sum_i[\mathrm{MFE}(B_i)-\mathrm{MFE}_{\rm exp}(B_i)]^2/s^2$, with $s=1.6\%$ the standard error of the measurement.
We accept every rate set whose $\chi^2$ exceeds the lowest value found, $4.62$, by no more than $9.49$, the $95\%$ confidence region for four fitted parameters; $189$ sets pass. The best-fit set has $\bar{k}_r=2.67\times10^{6}$, $\bar{k}_f=3.10\times10^{6}$, $r_A=1.19\times10^{6}$ and $r_B=7.36\times10^{5}$~s$^{-1}$, a lifetime of $266$~ns. The best-detectability set has $\bar{k}_r=7.69\times10^{6}$, $\bar{k}_f=2.72\times10^{6}$, $r_A=4.95\times10^{6}$ and $r_B=5.33\times10^{5}$~s$^{-1}$, a lifetime of $216$~ns and $\chi^2=10.29$, well within the accepted range (Fig.~\ref{fig:spin}\textit{A}).

\subsection*{Yield over field directions}
Because the yield is the same for opposite field directions, a hemisphere contains every direction. For each accepted rate set we compute $\Phi_{\rm sig}$ at $60$ directions spread evenly over the hemisphere and fit these yields with an even polynomial of degree six in the components of the field direction. The fitted function gives the yield in every direction, from which we take $\Phi_{\rm sig}^{\max}$, $\Phi_{\rm sig}^{\min}$ and $\langle\Phi_{\rm sig}\rangle$. For the best-fitting and best-detectability sets, a direct computation at $450$ directions gives the same $\Gamma$ to within $1\%$, and the maps in Fig.~\ref{fig:spin}\textit{B} are fitted to these $450$ yields.

We find $\delta(\Delta)$ by scanning pairs of directions $\Delta$ apart over the sphere with the fitted yield. Repeating this scan for every accepted rate set shows that the best-detectability set also gives the shortest times for $\Delta=15^\circ$ and $5^\circ$.

A bird in level flight keeps the field at its inclination $I$. As it turns, the field direction in the molecular frame moves around a circle at $90^\circ-I$ from the local vertical. How CRY4a is oriented in the eye is not known, so we try orientations spread evenly over a hemisphere and keep the most favourable for each comparison. A single orientation fixed for all comparisons raises the required density by less than $20\%$. The avian compass reads the tilt of the field lines to tell poleward from equatorward \cite{Wiltschko1972}, which a turning bird can do by comparing opposite headings. These lie $2(90^\circ-I)\approx42^\circ$ apart in field direction. Between opposite headings $\delta$ is at most $0.15\%$, so detection within 5 minutes needs about twelve times the reference density. Between headings $15^\circ$ or $5^\circ$ apart, $\delta$ is at most $0.022\%$ or $0.0072\%$. This is about a third of $\delta(\Delta)$ for field directions the same angle apart, because when the bird turns by a small angle, the field direction seen by CRY4a moves by $\cos I\approx0.36$ of that angle. With these values of $\delta$, Eq.~\ref{eq:density_req} gives about $600$ and $5400$ times the reference density within 5 minutes. All these values of $\delta$ use the fitted yield. For opposite headings we also computed the yields directly from the spin dynamics, and $\delta$ was the same.

\subsection*{Use of artificial intelligence}
We used Claude (Opus 5.6, Anthropic) to help rewrite and correct the text, to search the literature and check references, and to help optimize, rewrite and organize the code. We also used ChatGPT (GPT-6.2 Astra, OpenAI) to search the literature. The authors reviewed and verified all of their output and take full responsibility for the content.

\section*{Data availability}
The code and data needed to reproduce the results and figures are available at \url{https://github.com/OwaissTalbi1/Moonless-Night-Magnetoreception-in-Migratory-Songbirds}.

\section*{Author contributions}
C.S. designed research; O.T., R., H.Z.-H., and C.S. performed research; O.T. analyzed data; and O.T., C.S., R., and H.Z.-H. wrote the paper.

\section*{Competing interests}
The authors declare no competing interest.

\section*{Acknowledgments}
We thank Dennis Salahub and Daniel Oblak for helpful discussions. This work was supported by the Natural Sciences and Engineering Research Council through its Discovery Grant program and the Alliance Quantum Consortia grants `Quantum Enhanced Sensing and Imaging (QuEnSI)' and `Alliance for Research and Applications of Quantum Network Entanglement (ARAQNE)', as well as the National Research Council of Canada through its Quantum Sensing Challenge Program.

\bibliographystyle{unsrtnat}
\bibliography{references}

\end{document}